\documentclass[twocolumn, prx, showpacs,superscriptaddress]{revtex4-2}
\usepackage{graphicx}
\usepackage{dcolumn}
\usepackage{bm}
\usepackage{xspace}
\usepackage{amsmath}
\usepackage{amsfonts}
\usepackage{amssymb}
\usepackage{xcolor}
\usepackage{float}
\usepackage{multirow}
\usepackage{todonotes}
\usepackage{hyperref}
\usepackage{booktabs}
\usepackage{afterpage}
\usepackage{longtable}

\definecolor{link}{rgb}{0.1,0.1,0.9}
\hypersetup{colorlinks=true,linkcolor=link,citecolor=link,urlcolor=link,linktocpage}
\newcolumntype{C}[1]{>{\PreserveBackslash\centering}p{#1}}
\newcommand{\NCTO}{Na$_2$Co$_2$TeO$_6$\xspace}

\begin{document}
\preprint{APS/123-QED}

\title{Revised crystal structure, disordered spin dynamics, and dichotomous magnetic excitations in a field-induced intermediate state of the honeycomb Kitaev magnet Na$_2$Co$_2$TeO$_6$}

\author{Suheon Lee}
\affiliation{Center for Artificial Low Dimensional Electronic Systems, Institute for Basic Science (IBS), Pohang 37673, Republic of Korea}
\affiliation{Center for Integrated Nanostructure Physics, Institute for Basic Science (IBS), Suwon 16419, Republic of Korea}
\affiliation{Sungkyunkwan University, Suwon 16419, Republic of Korea}

\author{Poonam Yadav}
\affiliation{Center for Integrated Nanostructure Physics, Institute for Basic Science (IBS), Suwon 16419, Republic of Korea}
\affiliation{Sungkyunkwan University, Suwon 16419, Republic of Korea}
\affiliation{Center for Van der Waals Quantum Solids, Institute for Basic Science (IBS), Pohang 37673, Republic of Korea}

\author{Raju Kalaivanan}
\affiliation{Institute of Physics, Academia Sinica, Taipei 11529, Taiwan}

\author{Xianghan Xu}
\affiliation{Keck Center for Quantum Magnetism, Rutgers University, Piscataway, New Jersey 08854, USA}
\affiliation{Department of Physics and Astronomy, Rutgers University, Piscataway, New Jersey 08854, USA}

\author{Kapil Kumar}
\affiliation{Center for Van der Waals Quantum Solids, Institute for Basic Science (IBS), Pohang 37673, Republic of Korea}

\author{Matthias J. Gutmann}
\affiliation{ISIS Facility, Rutherford Appleton Laboratory, Chilton, Didcot OX11 0QX, United Kingdom}

\author{Christian Balz}
\affiliation{ISIS Facility, Rutherford Appleton Laboratory, Chilton, Didcot OX11 0QX, United Kingdom}

\author{J. Ross Stewart}
\affiliation{ISIS Facility, Rutherford Appleton Laboratory, Chilton, Didcot OX11 0QX, United Kingdom}

\author{Chennan Wang}
\affiliation{PSI Center for Neutron and Muon Sciences CNM, 5232 Villigen, Switzerland}

\author{Zurab Guguchia}
\affiliation{PSI Center for Neutron and Muon Sciences CNM, 5232 Villigen, Switzerland}

\author{Hubertus Luetkens}
\affiliation{PSI Center for Neutron and Muon Sciences CNM, 5232 Villigen, Switzerland}

\author{Sang-Wook Cheong}
\affiliation{Keck Center for Quantum Magnetism, Rutgers University, Piscataway, New Jersey 08854, USA}
\affiliation{Department of Physics and Astronomy, Rutgers University, Piscataway, New Jersey 08854, USA}

\author{Raman Sankar}
\affiliation{Institute of Physics, Academia Sinica, Taipei 11529, Taiwan}

\author{Kwang-Yong Choi}
\email[]{choisky99@skku.edu}
\affiliation{Department of Physics, Sungkyunkwan University, Suwon 16419, Republic of Korea}

\author{Sungkyun Choi}
\email[]{sungkyunchoi@ibs.re.kr}
\affiliation{Center for Integrated Nanostructure Physics, Institute for Basic Science (IBS), Suwon 16419, Republic of Korea}
\affiliation{Sungkyunkwan University, Suwon 16419, Republic of Korea}
\affiliation{Center for Van der Waals Quantum Solids, Institute for Basic Science (IBS), Pohang 37673, Republic of Korea}

\begin{abstract}
\NCTO is a primary 3$d$ Kitaev magnet characterized by strong electronic correlations; however, its properties are not fully understood. In this study, we present a revised nuclear structure based on single-crystal neutron diffraction at ambient conditions, along with spin dynamics under magnetic fields investigated via muon spin relaxation and rotation and inelastic neutron scattering. Structural analysis resolves inconsistencies in the Na-ion ordering by revealing a triangular Na layer between the Co-based honeycomb planes. Transverse-field muon experiments confirm a quantum phase transition induced by a magnetic field at 5.7~T to a quantum-disordered state. Inelastic neutron scattering at 8.55 T applied along the $a$ axis reveals dichotomous magnetic excitations between low-energy magnons coexisting with high-energy spinons. These findings indicate the emergence of a spin liquid--like state within a partially polarized background, highlighting the potential of this system for exploring field-induced quantum phenomena associated with Kitaev magnetism.
\end{abstract}
\maketitle

\section{Introduction}
The spin-1/2 Kitaev honeycomb lattice has attracted considerable attention over the past decade as a promising platform for realizing the elusive Kitaev quantum spin liquid (QSL) state~\cite{Kitaev2006, Jackeli2009}. The successful material application of the Kitaev model to $5d$ iridates~\cite{Singh2012} and $4d$ ruthenates~\cite{Plumb2014} has fueled intensive efforts to identify experimental signatures of fractionalized Majorana fermions and non-Abelian anyons~\cite{Kitaev2006}.

Recently, honeycomb-lattice compounds incorporating edge-sharing octahedra with 3$d$ Co ions have emerged as viable candidates for hosting bond-dependent Kitaev interactions~\cite{Sano2018, Liu2018, Motome2020, Das2021, Winter2022, Kim2022b, Kang2023}. Compared with their heavier 4$d$ and 5$d$ counterparts, these 3$d$ systems feature more localized magnetic moments, stronger electronic correlations, and decreased spin-orbit coupling. The reduced spin-orbit coupling in the 3$d$ system still allows for appreciable Kitaev interactions for those close to the ideal honeycomb structure, with minimal perturbation originating from non-cubic crystal fields~\cite{Liu2018}. Therefore, it offers a distinct energy landscape for exploring Kitaev magnetism.

\begin{figure}[t!]
	\includegraphics[width=\linewidth]{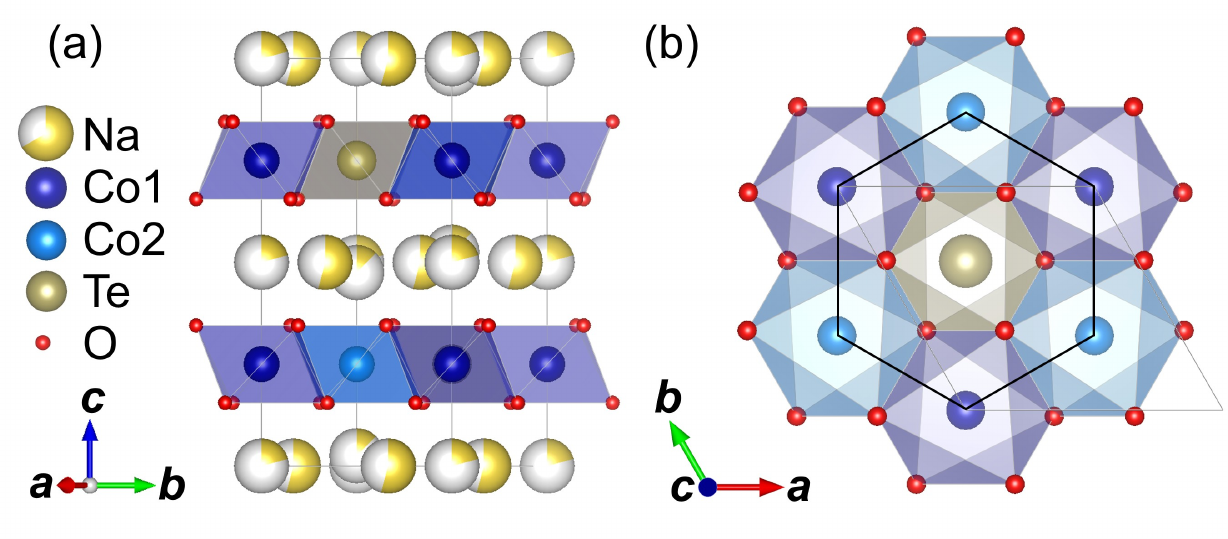}
	\caption{(a) Refined crystal structure of \NCTO at 290~K, showing a unit cell along the $c$ axis (0~$\leq$~z~$\leq$~1). (b) A single honeycomb layer within the structure, composed of two inequivalent CoO$_6$ octahedra (highlighted in the range 0.125~$\leq$~z~$\leq$~0.375). The structure corresponds to Model 4 (as described in the main text).}
	\label{str}
\end{figure}

Among various 3$d$-based materials, \NCTO has been identified as a leading candidate, known for stabilizing effective $J_{\mathrm{eff}}=1/2$ moments, originating from high-spin Co$^{2+}$ ions (d$^{7}$) in a nearly ideal honeycomb lattice. Intervening Na-ion layers separate the honeycomb layers and function as spacers, as shown in Fig.~\ref{str}. However, like other candidate Kitaev systems, such as Na$_2$IrO$_3$~\cite{Liu2011, Choi2012}, Li$_2$IrO$_3$~\cite{Choi2019, Biffin2014:beta, Biffin2014:gamma, Modic2014}, and $\alpha$-RuCl$_3$~\cite{Sears2015}, \NCTO exhibits long-range magnetic order at low temperatures. Specifically, it undergoes a transition to a zigzag antiferromagnetic (AFM) phase at $T_\mathrm{N1}$$\approx$~26~K, followed by two additional anomalies at lower temperatures~\cite{Viciu2007, Lefrancois2016, Bera2017, Xiao2019}. The onset of magnetic order, typically in a zigzag pattern, is attributed to the intricate competition between Kitaev and non-Kitaev interactions~\cite{Songvilay2020, Yao2020, Lee2021:NMR, Yao2022, Kim2022a, Sanders2022}.

To suppress this magnetic order and stabilize a QSL state, the application of an external magnetic field---a conjugate field to the magnetic moment---is considered an effective approach, and is commonly employed in QSL studies~\cite{Ruiz2017, Do2017}. In \NCTO, the field of approximately 6~T is sufficient to suppress long-range magnetic order, introducing a field-driven disordered intermediate state. At higher fields, beyond 10~T, the system evolves into a spin-polarized state~\cite{Lin2021, Pilch2023}. The accessibility of this spin- liquid-like regime within a moderate magnetic field range highlights \NCTO as a prototypical system for investigating Kitaev magnetism and fractional excitations.

Despite numerous theoretical and experimental investigations, several important questions remain open regarding the ambient and field-induced phases of \NCTO. These include the role of Na-ion disorder in modifying magnetic exchange pathways and characteristics of the field-induced intermediate phase. Addressing these issues is essential for advancing the understanding of frustration and quantum fluctuations in Co-based honeycomb magnets.

Herein, we investigated the crystal structure at zero field and spin excitations in the field-induced intermediate state of \NCTO using complementary neutron and muon spectroscopy techniques. Neutron diffraction identified a triangular ordering of Na ions, resolving previous discrepancies in structural models. Zero-field muon spin relaxation and rotation measurements revealed the presence of unquenched quantum fluctuations, even within the magnetically ordered state. Under applied magnetic fields, muon spectroscopy uncovered disordered spin dynamics associated with dichotomous spin excitations, which were further confirmed by inelastic neutron scattering. These results underscore the role of unquenched quantum fluctuations at ambient conditions and their amplification under magnetic fields, advancing the case for a field-induced spin liquid--like state in \NCTO.

The remainder of this paper is organized as follows. Section~\ref{sec:exp} outlines the experimental procedures. Section~\ref{sec:res:dis} presents the results and discussion, including Section~\ref{sec:str} on the refined crystal structure, Secs.~\ref{sec:muon:ZF} and \ref{sec:muon:TF} on muon measurements at zero and high fields, respectively, and Sec.~\ref{sec:INS} on high-field inelastic neutron scattering. Section~\ref{sec:conclusion} summarizes the conclusions.

\begin{figure}[t!]
	\includegraphics[width=\linewidth]{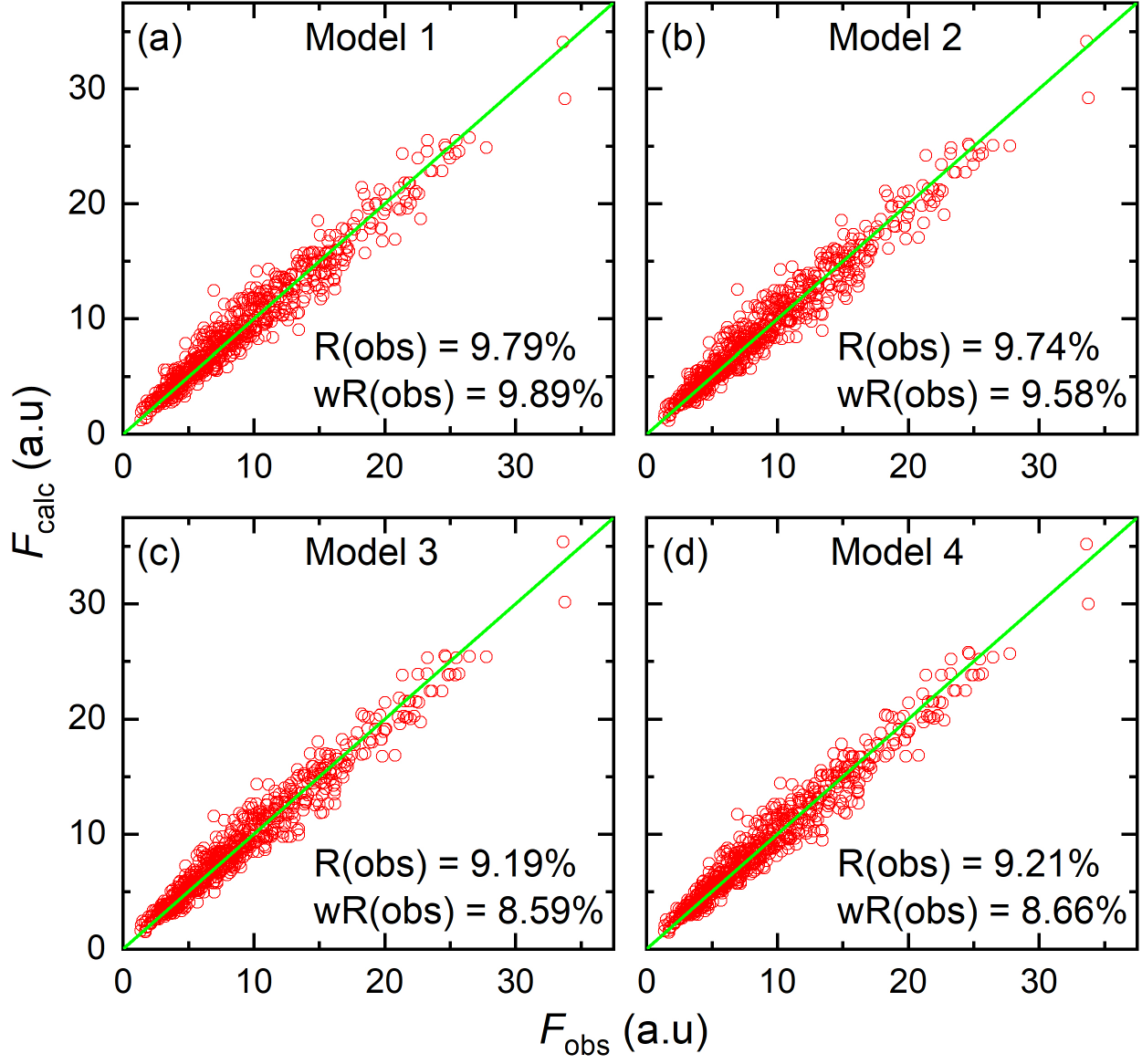}
	\caption{Neutron diffraction refinement results for four structural models of \NCTO: (a) Model 1, (b) Model 2, (c) Model 3, and (d) Model 4. The corresponding refined crystal structures and Na-ion arrangements are shown in Fig.~\ref{str_4comp}.}
	\label{ND_res}
\end{figure}

\section{Experimental details}
\label{sec:exp}
Single crystals of \NCTO were grown using the self-flux method~\cite{Lee2021:NMR}. The polycrystalline powder was synthesized by heating a stoichiometric mixture of Na$_2$O, Co$_3$O$_4$, and TeO$_2$ at 800~$^{\circ}$C in air for 100 h in a platinum crucible. The resulting powder was finely ground using a mortar and pestle, then gradually heated to 900~$^{\circ}$C at a rate of 5~$^{\circ}$C/min in air. The temperature was maintained at 900~$^{\circ}$C for 30~h, followed by slow cooling to 500~$^{\circ}$C at a rate of 3~$^{\circ}$C/h. Upon reaching room temperature, light-purple single crystals of \NCTO were obtained, typically measuring $3\times3\times 0.3$~mm$^3$. Residual flux was removed by sequential washing with 100~$^{\circ}$C water and 1M NaOH solution.

Neutron-diffraction experiments were performed at the single crystal diffractometer (SXD) beamline at the ISIS Neutron and Muon Source in Didcot, UK, employing the time-of-flight Laue technique to access extensive three-dimensional (3D) volumes of reciprocal space in a single measurement~\cite{Keen2006}. Crystals were pre-screened by x-ray Laue diffraction, followed by quality validation with neutron Laue diffraction at room temperature. A large plate-like single crystal ($\approx$~1~cm in diameter) was selected for neutron measurements. Data were collected at four rotation angles (10$^{\circ}$, 80$^{\circ}$, 230$^{\circ}$, and 290$^{\circ}$) at 290~K over a total acquisition time of 10~h, ensuring comprehensive momentum-space coverage. A total of 692 Bragg peaks with intensities $I > 3.0 \times \sigma(I)$ were included in the Rietveld refinements, where $I$ and $\sigma(I)$ denote the measured intensity and its standard deviation, respectively. Structural refinements were conducted using the JANA2006 software package~\cite{Petricek2014}.

\begin{figure*}[t!]
	\includegraphics[width=\linewidth]{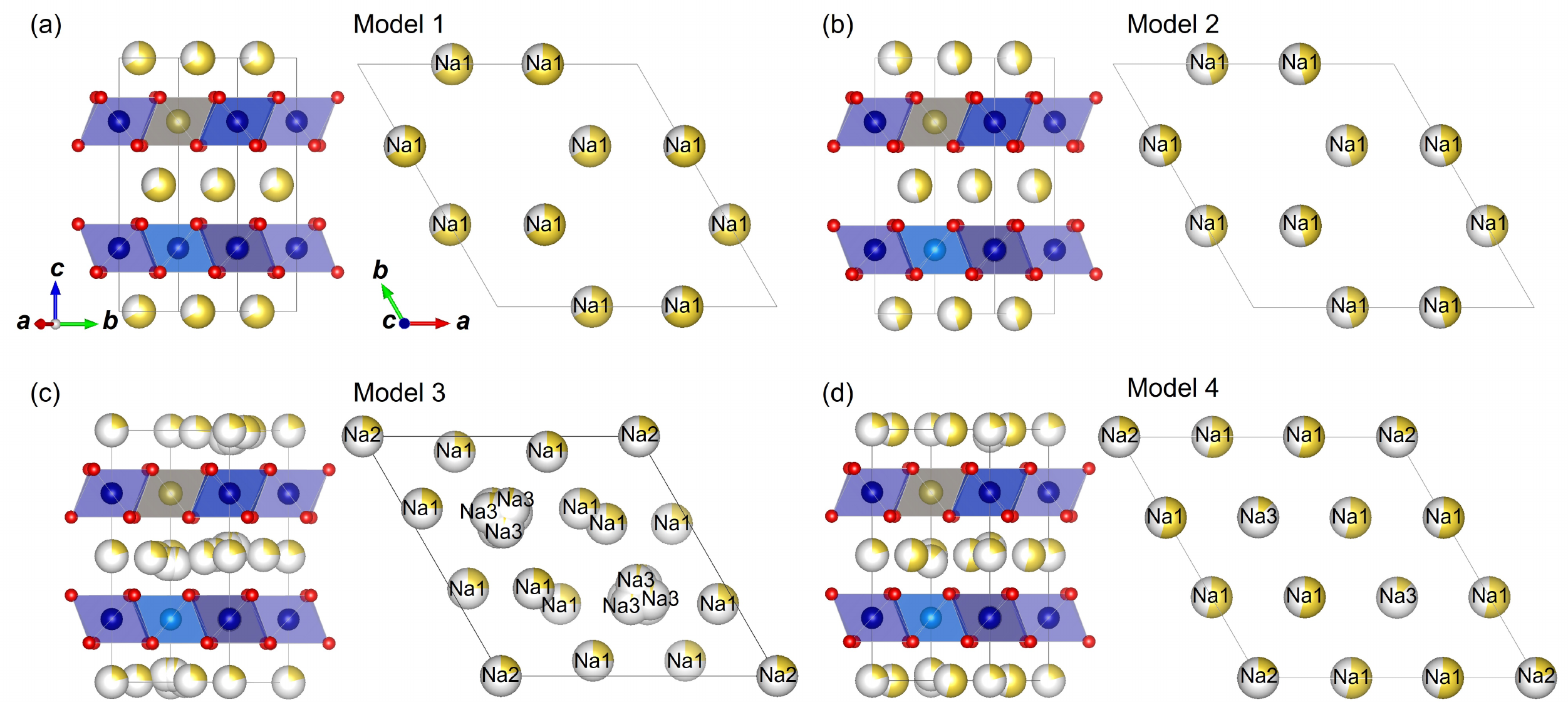}
	\caption{Refined crystal structures of \NCTO based on the four evaluated models in this study: (a) Model 1, (b) Model 2, (c) Model 3, and (d) Model 4. The right panels depict the corresponding Na-ion arrangements for each model.}
	\label{str_4comp}
\end{figure*}

Muon spin relaxation and rotation ($\mu$SR) measurements were carried out at Paul Scherrer Institute (Villigen, Switzerland). Zero-field (ZF)-$\mu$SR experiments were conducted on the general-purpose surface-muon (GPS) spectrometer using a $^4$He cryostat (over the temperature range $1.6$~K$<T<150$~K). Randomly oriented single crystals were wrapped in an aluminum foil and mounted on the sample holder, yielding an effectively powder-averaged response. Background signals were minimized by operating in the Veto mode. Due to limited sample availability, the large crystals were used for high-field $\mu$SR experiments, ensuring their consistent comparisons with the high-field inelastic neutron scattering result. ZF-$\mu$SR measurements utilized the remaining small fragments from the same growth batches. Transverse-field-$\mu$SR (TF-$\mu$SR) measurements ($1$~T$<H<8$~T) were conducted on the HAL-9500 spectrometer using a dilution fridge ($0.1$~K$<T<4$~K) and a $^4$He cryostat ($4$~K$<T<100$~K). For TF-$\mu$SR experiments, \NCTO single crystals were co-aligned along the $a$ axis and attached to a silver sample holder using GE varnish. This configuration reflects practical constraints on crystal size and quantity for the high-field experiments, requiring cutting and co-aligning the available large pieces to match the instrument geometry and to secure a sufficient sample amount. All TF experiments were performed in the spin-rotated mode, with the initial muon spin polarization oriented perpendicular to the $a$ axis and the transverse field applied along the $a$ axis. The $\mu$SR data were analyzed with the MUSRFIT software package with GPU acceleration~\cite{Suter2012, Adelmann2016, Locans2017, Locans2018}.

Inelastic neutron scattering (INS) experiments were performed using the LET time-of-flight spectrometer at ISIS~\cite{Bewley2011}. Approximately $6.4$~g of \NCTO single crystals were prepared using x-ray Laue diffraction to ensure accurate alignment of the $a$ and $c$ axis. The crystals were mounted on an aluminum plate with the $c$-axis perpendicular to the surface. An incident neutron energy of $E_\textrm{i}=28$~meV was used, with a chopper frequency of 240~Hz and a pulse remover frequency of 120~Hz. This setup enabled simultaneous measurements at multiple incident neutron energies ($E_\textrm{i}=8.5$, 4.02, and 2.3~meV). Experiments were performed at $T=2.7$ and 30~K under an applied magnetic field of 8.55~T along the $a$ axis. The sample was rotated in 2$^\circ$ increments from 0$^\circ$ to 168$^\circ$, where 0$^\circ$ corresponds to alignment along the $c$ axis. The data were analyzed by using the HORACE software suite~\cite{Ewings2016}.

\begin{table*}[t!]
	\caption{Refined structural parameters of \NCTO at 290~K based on four different structural models ($P6_322$, No.~182). Wyckoff sites correspond to atomic positions. U$_{\rm iso}$ represents the isotropic atomic displacement parameter (\AA$^2$), and Occ denotes occupancy.
	}
	\label{tab_4comp}
	\setlength{\extrarowheight}{3pt}
	\setlength{\tabcolsep}{1pt}
	\begin{tabular}{|c|ccc|c|c|c|ccc|c|c|}
		\hline
		\multicolumn{6}{|c|}{Model 1}                                    &                   \multicolumn{6}{c|}{Model 2}                   \\ \hline
		Atom    &    $x$     &     $y$     &     $z$     &    U$_{\rm iso}$     &    Occ    &    Atom    &    $x$     &     $y$     &     $z$     &    U$_{\rm iso}$     &    Occ    \\ \hline
		Na1(6g)   &  0.662(5)  &      0      &      0      & 0.085(14)  &    2/3    &  Na1(6g)   &  0.665(7)  &      0      &      0      & 0.049(14)  &  0.46(3)  \\
		Co1(2b)   &     0      &      0      &    0.25     &  0.005(6)  &     1     &  Co1(2b)   &     0      &      0      &    0.25     &  0.003(5)  &     1     \\
		Co2(2d)   &   0.6667   &   0.3333    &    0.25     &  0.007(4)  &     1     &  Co2(2d)   &   0.6667   &   0.3333    &    0.25     &  0.008(4)  &     1     \\
		Te1(2c)   &   0.3333   &   0.6667    &    0.25     & 0.0079(19) &     1     &  Te1(2c)   &   0.3333   &   0.6667    &    0.25     & 0.0088(19) &     1     \\
		O1(12i)   & 0.6425(8)  & $-$0.0265(5)  & 0.34478(16) & 0.0099(10) &     1     &  O1(12i)   & 0.6421(8)  & $-$0.0266(5)  & 0.34477(16) & 0.0100(10) &     1     \\ \hline
\hline
		\multicolumn{6}{|c|}{Model 3}                                    &                   \multicolumn{6}{c|}{Model 4}                   \\ \hline
		Atom    &    $x$     &     $y$     &     $z$     &    U$_{\rm iso}$     &    Occ    &    Atom    &    $x$     &     $y$     &     $z$     &    U$_{\rm iso}$     &    Occ    \\ \hline
		Na1(12i)  &  0.699(5)  &  0.064(6)   &  0.006(2)   &  0.023(9)  & 0.256(8) &  Na1(6g)   &  0.665(6)  &      0      &      0      & 0.063(14)  & 0.525(15) \\
		Na2(2a)   &     0      &      0      &      0      &  0.03(2)   &  0.22(5)  &  Na2(2a)   &     0      &      0      &      0      &  0.03(2)   &  0.20(5)  \\
		Na3(12i)  & 0.300(19)  &   0.68(5)   &  $-$0.030(9)  &  0.02(5)   & 0.041(12) &  Na3(4f)   &   0.3333   &   0.6667    &  $-$0.025(6)  & 0.014(16)  &  0.11(3)  \\
		Co1(2b)   &     0      &      0      &    0.25     &  0.006(5)  &     1     &  Co1(2b)   &     0      &      0      &    0.25     &  0.006(5)  &     1     \\
		Co2(2d)   &   0.6667   &   0.3333    &    0.25     &  0.009(4)  &     1     &  Co2(2d)   &   0.6667   &   0.3333    &    0.25     &  0.008(3)  &     1     \\
		Te1(2c)   &   0.3333   &   0.6667    &    0.25     & 0.0077(17) &     1     &  Te1(2c)   &   0.3333   &   0.6667    &    0.25     & 0.0077(16) &     1     \\
		O1(12i)   & 0.6435(9)  & $-$0.0264(5)  & 0.34484(15) & 0.0107(10) &     1     &  O1(12i)   & 0.6433(8)  & $-$0.0265(4)  & 0.34484(14) & 0.0106(9)  &     1     \\ \hline	
	\end{tabular}
\end{table*}

\section{Results and Discussion}
\label{sec:res:dis}

\subsection{Single-crystal neutron diffraction at 290~K}
\label{sec:str}
We begin by examining the crystal structure of \NCTO. Figure~\ref{str} illustrates the structure based on Model 4 (discussed below). The compound crystallizes in a hexagonal, noncentrosymmetric lattice featuring honeycomb layers composed of two distinct types of CoO$_6$ octahedra within the $ab$ plane. In this structure, two inequivalent Co sites occupy different Wyckoff positions within the unit cell (see Table~\ref{tab_4comp}). TeO$_6$ octahedra are located at the centers of the honeycomb units, as shown in Fig.~\ref{str}(b). While the atomic positions of most ions are well-established, the precise arrangement of Na ions has remained a point of contention in the literature~\cite{Xiang2023, Bera2017, Viciu2007, Lefrancois2016}. Several studies suggest that Na ions are disordered over the 6g Wyckoff site within the $P6_322$ space group~\cite{Mukherjee2022, Xiao2019}, whereas others propose that Na atoms are randomly distributed across three distinct sites---12i, 12i, and 2a---within the same space group~\cite{Viciu2007, Lefrancois2016, Bera2017}. To resolve these inconsistencies and accurately determine the Na-ion positions, we performed single-crystal neutron diffraction measurements at 290~K.

The diffraction data were refined using four structural models. Figure~\ref{ND_res} presents the comparison between calculated ($F_{\rm calc}$) and observed ($F_{\rm obs}$) structure factor for the Bragg reflections, while the corresponding refined crystal structures are illustrated in Fig.~\ref{str_4comp}. The extracted structural parameters are summarized in Table~\ref{tab_4comp}.

\begin{figure*}[t!]
	\centering
	\includegraphics[width=\linewidth]{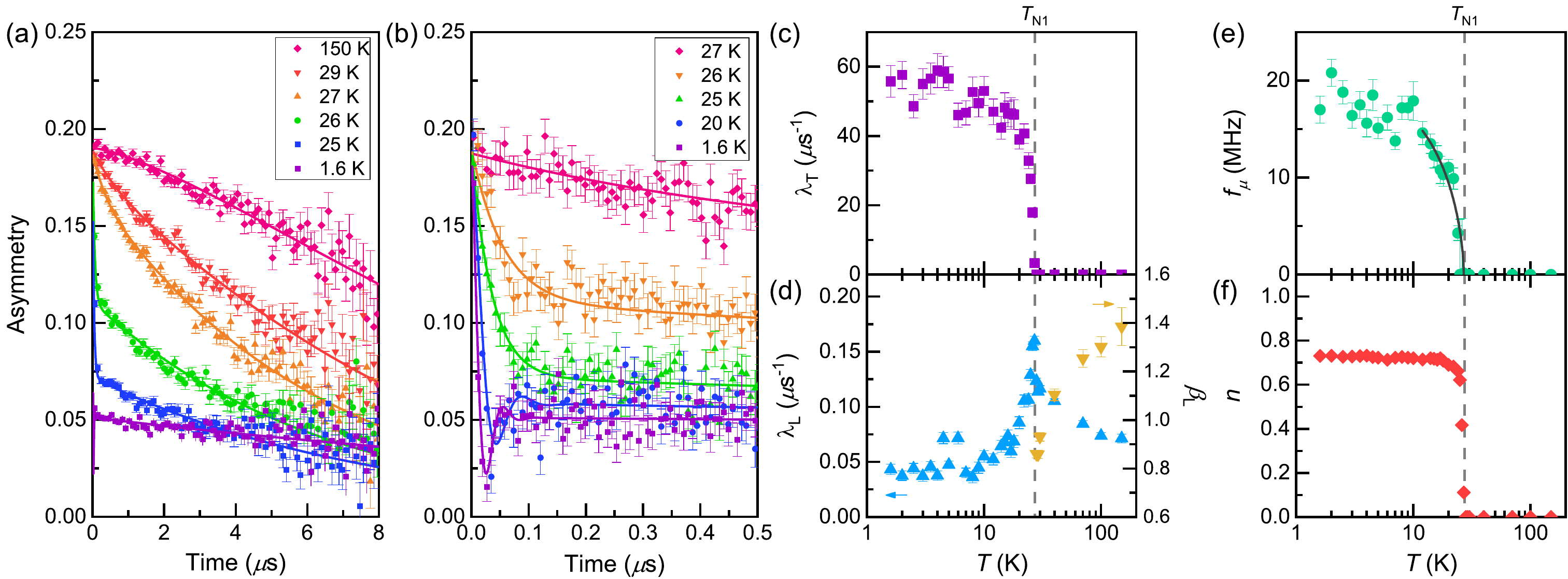}
	\caption{(a) Representative zero-field (ZF)-$\mu$SR spectra at selected temperatures. (b) Early-time region of the ZF-$\mu$SR spectra, highlighting the onset of magnetic order. Solid curves in (a) and (b) represent fits based on models described in the text. (c) Temperature dependence of the transverse muon spin-relaxation rate, $\lambda_\textrm{T}$. (d) Longitudinal relaxation rate, $\lambda_\textrm{L}$ (left axis), and stretched exponential, $\beta_\textrm{L}$ (right axis) as functions of temperature. (e) Muon-spin precession frequency versus temperature; the solid line is a fit using an order-parameter--like function. (f) Transverse signal volume fraction as a function of temperature.}
	\label{Figure_ZF}
\end{figure*}

In Models 1 and 2, we adopted structures from previous reports~\cite{Xiao2019, Mukherjee2022}, where Na atoms occupy a single 6g Wyckoff site. In Model 1, a stoichiometric composition was assumed by fixing the Na occupancy at 2/3 on the 6g site. This yielded reliability factors of R(obs) = 9.79\% and wR(obs) = 9.89\%. Model 2 relaxed this constraint by allowing the Na occupancy to vary freely, resulting in a marginal improvement in reliability parameters, R(obs) = 9.74\% and wR(obs) = 9.58\%. The refined Na occupancy decreased to 0.46(3), indicating that Na does not fully occupy the 6g site. Model 3 followed structural models from other reports~\cite{Viciu2007, Lefrancois2016, Bera2017}, where Na atoms are distributed across three Wyckoff sites: 12$i$, 2$a$, and 12$i$. The Na occupancies were refined under the constraint that their total sum matches the nominal composition. This model produced significantly lower reliability factors, with R(obs)=9.19\% and wR(obs)=8.59\%, compared to Models 1 and 2. We further refined Model 3 by modifying the fractional coordinates of Na1 and Na2 to ($x$, 0, 0) and (1/3, 2/3, $z$), respectively (hereafter referred to as Model 4). These positions closely match those reported in original structural studies~\cite{Viciu2007, Lefrancois2016, Bera2017}. In addition, the Wyckoff positions for Na1 and Na3 were updated from 12$i$ to 6$g$ and 12$i$ to 4$f$, respectively. Rietveld refinements using Model 4 yielded improved reliability factors of R(obs) = 9.21\% and wR(obs) = 8.66\%. Definitions and details of the reliability parameters, such as R(obs) and wR(obs), can be found elsewhere~\cite{Yadav2023}.

We identify preferred models among candidates based on quantitative and qualitative refinement results. In comparing the reliability parameters of all models in Fig.~\ref{ND_res}, Model 1 exhibits the poorest results, whereas Model 2 shows a slight decrease [$\Delta$R(obs)~$\approx$~$-$~0.05\% and $\Delta$wR(obs)~$\approx$~$-$~0.31\%]. However, the reliability factors for Models 1 and 2 are significantly higher than those for Models 3 and 4 [$\Delta$R(obs)~$\approx$~0.56\% and $\Delta$wR(obs)~$\approx$~1.11\% based on the difference between the averaged values]. This difference in reliability factors confidently excludes Models 1 and 2~\cite{Ohoyama2005, Balz2017, Yadav2023, Datta2025}. In contrast, the differences in R factors for Models 3 and 4 are rather comparable. Model 3 produces slightly lower values [$\Delta$R(obs)~$\approx$~$-$~0.02\% and $\Delta$wR(obs)~$\approx$~$-$~0.07\%] compared to Model 4. However, the difference is less than 0.1\%, which might not be sufficient to prefer one model over the other quantitatively. An important criterion for determining an accurate crystal structure is assessing whether the refined structure is physically sensible. As illustrated in Fig.~\ref{str_4comp}(c) for Model 3, the refined positions of Na ions are nonphysical, as they are too close to one another (Na3$-$Na3~$\approx$~0.4~\AA~and Na1$-$Na1~$\approx$~0.59~\AA), compared to the ionic radius of Na$^{+}$ ($\approx$~1 to 1.2~\AA). This indicates significant atomic overlap, which is not realistic. Therefore, Model 4 is more probable than Model 3.

Having Model 4 selected, we now discuss its possible physical implications. The structural details in this study, particularly Na-site occupancy and disorder, can be important for understanding the magnetism of \NCTO, as the Na arrangement and occupancy can influence magnetic properties, as reported in recent studies. For example, ab initio calculations indicate that the nearest-neighbor exchange interaction varies with Na disorder~\cite{Xiang2023}, attributed to low-energy modes generated by an external magnetic field in the pursuit of a Kitaev quantum spin liquid state. Additionally, structural disorder involving Na ions relates to short-range spin-spin correlations~\cite{Samarakoon2021}. These observations can be explained mainly by changes in the interlayer exchange interaction due to Na occupancy and disorder.

Our results indicate that the preferred Model 4 contains Na ions, which form a regular triangular sublattice placed between the Co-based honeycomb layers [see Figs.~\ref{str} and~\ref{str_4comp}(c)], differing from other models considered in this study. This suggests that Na ions in Model 4 will create a more uniform electrostatic potential within the unit cell. This result points to a potential preference for the realization of Kitaev physics in the two-dimensional Co layer. Thus, compounds having stoichiometric compositions are more likely to achieve the Kitaev quantum spin liquid state under high magnetic fields. Consequently, our structural models and their detailed comparisons can illuminate the magnetic properties of this material, particularly its proximity to a Kitaev quantum spin liquid state, with potential tuning using Na ions for future research.

\begin{figure}[t!]
	\centering
	\includegraphics[width=\linewidth]{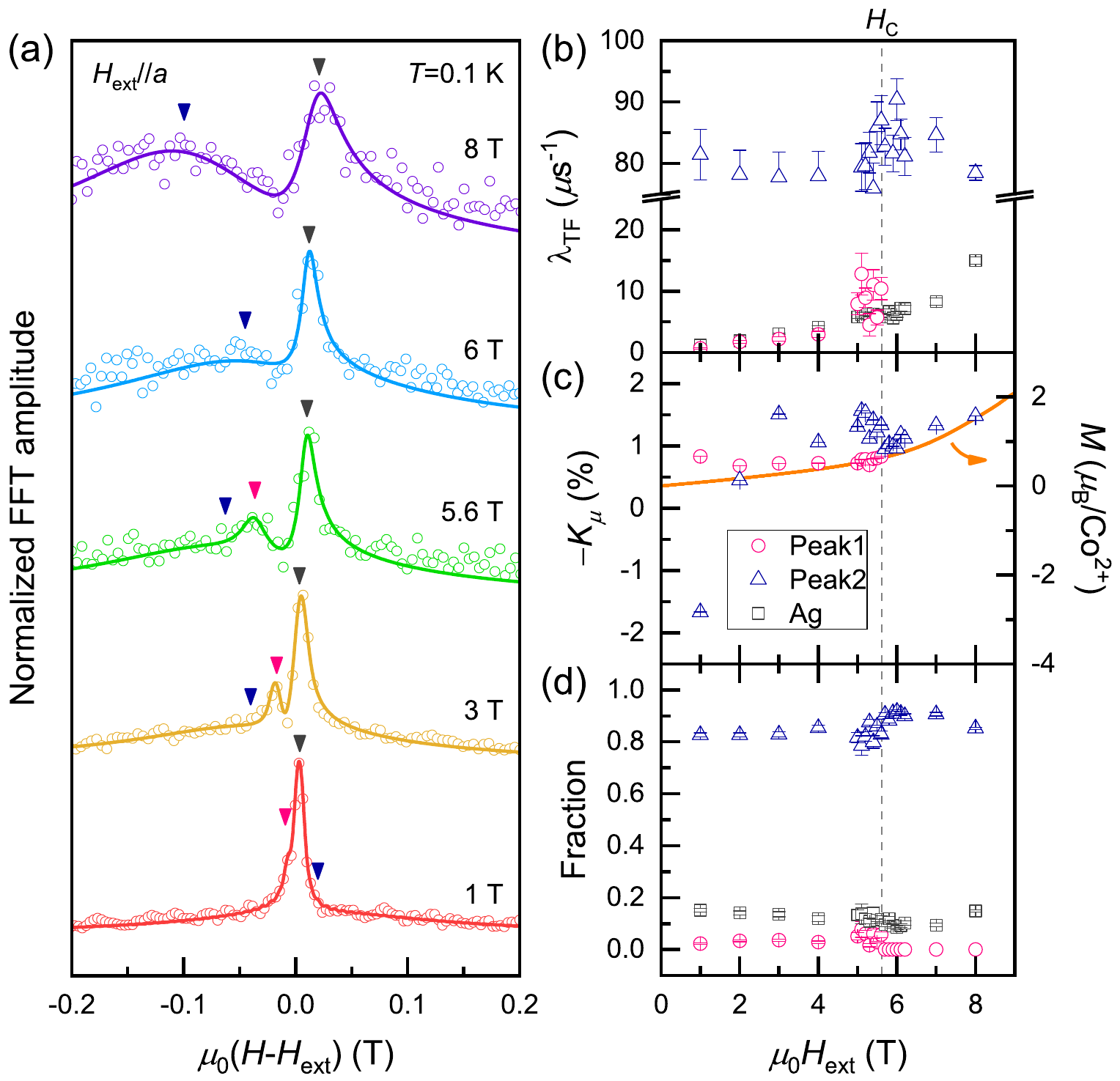}
	\caption{(a) Transverse-field (TF)-$\mu$SR spectra at $T$~=~0.1~K. Solid curves represent fits to the data. Downward navy, pink, and gray triangles mark the broad and sharp sample components and the Ag reference signal from the sample holder, respectively. (b) TF dependence of the muon spin relaxation rate, $\lambda_\textrm{TF}$. (c) Muon Knight shifts as a function of the applied field and comparison with the bulk magnetization data at 2~K. (d) The volume fraction of each signal component versus the field. The vertical dashed line in panels (b)$-$(d) indicates the critical field $\mu_0H_\textrm{C}=5.7$~T.}
	\label{Figure_TF-1}
\end{figure}

\subsection{Muon-spin rotation and relaxation at zero field}
\label{sec:muon:ZF}
To investigate the magnetic ground state and intrinsic spin dynamics of \NCTO, we performed ZF-$\mu$SR experiments, as shown in Fig.~\ref{Figure_ZF}. In the paramagnetic phase, the ZF-$\mu$SR asymmetry exhibits a Gaussian-like decay with time [see Fig.~\ref{Figure_ZF}(a)]. Upon cooling, the muon spin depolarization rate increases markedly, with an abrupt drop in asymmetry observed at $T_\textrm{N1}=27$~K in the early-time region. A closer inspection of this initial time window reveals a rapid relaxation within $0.2$~$\mu$s [Fig.~\ref{Figure_ZF}(b)], a hallmark of strongly frustrated antiferromagnets. With further cooling, coherent muon spin oscillations emerge and intensify, indicating the development of magnetic order below $T_\textrm{N1}$~\cite{Jiao2024, Miao2024}. Contrary to the earlier works~\cite{Miao2024,Jiao2024}, we find no loss of the initial asymmetry at early times.

The ZF-$\mu$SR spectra above $T_\textrm{N1}$ are well described by a stretched exponential function: $P_z(t)=P_z(0)\textrm{exp}[-(\lambda_\textrm{L}t)^{\beta_\textrm{L}}]$. In contrast, the spectra below $T_\textrm{N1}$ are modeled using a combination of simple exponential functions multiplied by a cosine term: $P_z(t)=P_z(0)[n\textrm{cos}(2\pi f_\mu t+\phi)\textrm{exp}(-\lambda_\textrm{T}t)+(1-n)\textrm{exp}(-\lambda_\textrm{L}t)]$, where $\lambda_\textrm{L}$ and $\lambda_\textrm{T}$ represent the longitudinal and transverse relaxation rates, respectively, $f_\mu$ is the muon precession frequency, $\phi$ is the initial phase of the muon spin, and $n$ ($1-n$) denotes the transverse (longitudinal) signal fraction. The obtained parameters are summarized in Figs.~\ref{Figure_ZF}(c)$-$(f). The temperature-dependent behavior of the extracted parameters is consistent with previous studies~\cite{Jiao2024}. A similar form of the ZF relaxation function was also utilized. Minor differences, such as small offsets in the absolute relaxation rate, can be attributed to variations in sample geometry and background conditions.

As the temperature decreases, $\lambda_\textrm{L}$ gradually increases and exhibits a $\lambda$-shaped peak at $T_\textrm{N1}$, marking the onset of magnetic order [blue triangles in Fig.~\ref{Figure_ZF}(d)]. This parameter reflects the evolution of spin fluctuations with temperature. Notably, a finite residual value of $\lambda_\textrm{L}~\approx~0.045$~$\mu$s$^{-1}$ persists below 8 K, indicating that quantum spin fluctuations remain active even within the magnetically ordered phase. This observation is qualitatively consistent with an earlier ZF-$\mu$SR study~\cite{Jiao2024}. In addition, the transverse component ($n$) emerges abruptly at $T_\textrm{N1}$ [Fig.~\ref{Figure_ZF}(f)], accompanied by a sharp increase in the transverse relaxation rate ($\lambda_\textrm{T}$) sharply increases below this temperature [Fig.~\ref{Figure_ZF}(c)]. Remarkably, $\lambda_\textrm{T}$ reaches relatively high values at base temperature, exceeding those reported in other Co-based frustrated spin systems exhibiting the long-range magnetic order~\cite{Takeshita2006, Yan2014, Lee2018}. This enhancement may result from a broad internal field distribution caused by a triple-$q$ magnetic structure or multidomain effects~\cite{Chen2021, Jiao2024}. At low temperatures, the value of $n$ saturates around 0.73, close to the powder-averaged value of 2/3, consistent with expectations for randomly oriented single crystals in $\mu$SR measurements. As shown in Fig.~\ref{Figure_ZF}(e), the muon spin oscillation frequency exhibits order-parameter--like behavior for $T<T_\textrm{N1}$ and is well described by $f_\mu(T)=f_\mu(0)[1-(T/T_\textrm{N1})]^\eta$ for $12~\textrm{K}<T<T_\textrm{N1}$, with $f_\mu=20(2)$~MHz and $\eta=0.59(8)$. It remains close to the mean-field value of 1/2, although $\eta$ is somewhat larger than the earlier values determined from neutron diffraction and ZF-$\mu$SR studies (0.44$-$0.47)~\cite{Jiao2024}. Note that a fit over the full range $T<T_\textrm{N1}$ yields $f_\mu=18.6(6)$~MHz and $\eta=0.49(5)$, which is in agreement with the earlier report and consistent with mean-field behavior. The thermal evolution of the stretched-exponent $\beta$ reflects a change in the predominant relaxation channel. Upon cooling, $\beta$ decreases from $1.38(7)$ at 150~K and levels off at $\approx 0.85$ below $30$ K, indicating a crossover from static nuclear dipolar depolarization (Gaussian-like shape) to a single electronic relaxation mechanism associated with the development of spin correlations by approaching $T_\mathrm{N1}$.

\subsection{Muon-spin rotation and relaxation up to 8 T}
\label{sec:muon:TF}

\begin{figure*}[t!]
	\centering
	\includegraphics[width=\linewidth]{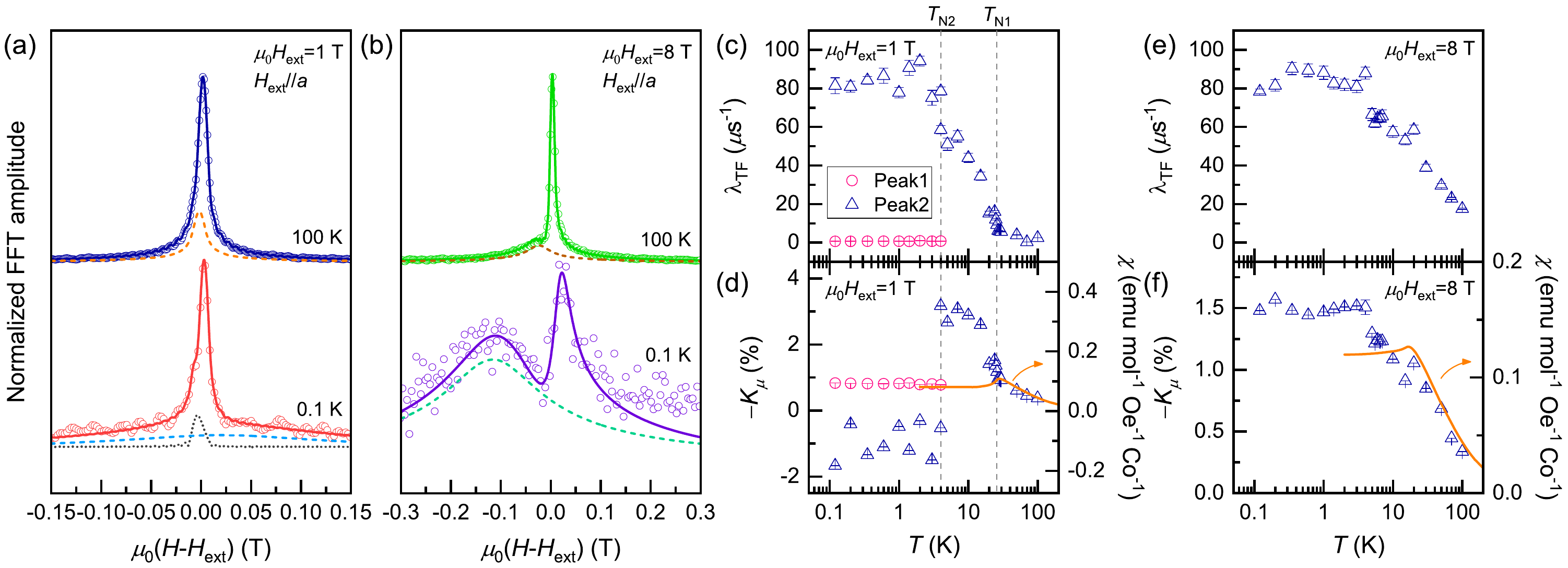}
	\caption{(a),(b) Representative transverse-field (TF)-$\mu$SR spectra at the highest and lowest measurement temperatures for $\mu_0H=1$~T and 8~T, respectively. Solid lines represent total fits; dotted and dashed lines indicate the sharp (Peak 1) and broad (Peak 2) signal components. (c) Temperature dependence of the muon-spin relaxation rate at 1~T. (d) Muon Knight shift as a function of temperature at 1~T. Vertical dashed lines in panels (c) and (d) mark the antiferromagnetic transition temperatures $T_\textrm{N1}$ and $T_\textrm{N2}$. (e) Temperature dependence of the muon-spin relaxation rate at 8~T. (f) Muon Knight shift versus temperature at 8~T.}
	\label{Figure_TF-2}
\end{figure*}

\begin{figure}[t]
	\centering
	\includegraphics[width=\linewidth]{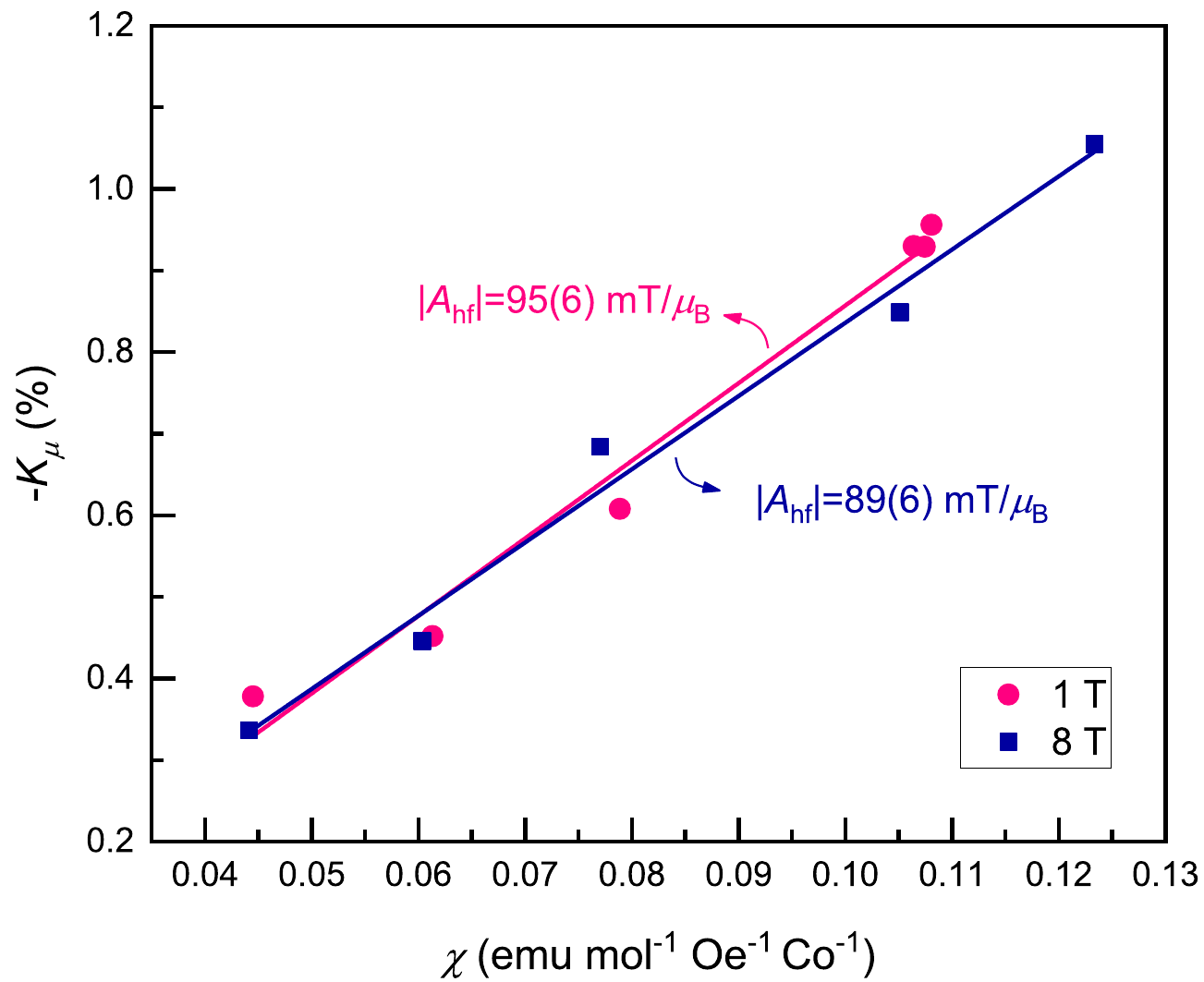}
	\caption{Clogston--Jaccarino plot of Peak 2 for the temperature ranges $T$=28~$-$~100~K for 1~T and $T$=20~$-$~100~K for 8~T. Solid lines represent linear fits to the data, as described in the text.}
	\label{Figure_TF-3}
\end{figure}

To explore the evolution of the magnetic phase under an applied magnetic field, we carried out TF-$\mu$SR measurements over the field range $\mu_0H_\textrm{ext}=1$-$8$~T. Figure~\ref{Figure_TF-1}(a) shows the fast Fourier transformed amplitudes of the TF-$\mu$SR spectra at $T=0.1$~K for selected magnetic fields. At $\mu_0H_\textrm{ext}=1$~T, the TF-$\mu$SR spectra reveal three distinct components: a sharp peak corresponding to the Ag sample holder (Ag, black triangle), a narrow signal from the sample (Peak 1, pink triangle), and a broad signal from the sample (Peak 2, navy triangle). Quantitative analysis of the TF-$\mu$SR spectra was performed using the single histogram fit method. The time-domain spectra were modeled as a sum of three exponentially damped cosine functions: $P_{\mathrm{TF}}(t)=\Sigma_{i=1}^{3} f_i \textrm{cos}(2\pi f_{\mu,i}t + \phi_i)\textrm{exp}(-\lambda_i t)$, where $f_i$ is the fractional amplitude, $f_{\mu,i}$ is the muon precession frequency, $\phi_i$ is the phase, and $\lambda_i$ is the transverse relaxation rate of each component. The extracted parameters are presented in Figs.~\ref{Figure_TF-1}(b)$-$~\ref{Figure_TF-1}(d).

As presented in Figs.~\ref{Figure_TF-1}(b)$-$~\ref{Figure_TF-1}(d), as the field increases, both sample-derived signals (Peaks 1 and 2) shift to lower fields, whereas the Ag reference signal remains nearly unchanged. Notably, Peak 1 disappears abruptly at $\mu_0H_\textrm{C}=5.7$~T, above which only the Ag signal and Peak 2 are observed. The transverse relaxation rate $\lambda_\textrm{TF}(H)$ of Peak 2 shows a slight increase just above $H_\textrm{C}$, followed by a decrease at higher fields (up to 8~T). In contrast, $\lambda_\textrm{TF}(H)$ for Peak 1 increases nearly linearly with the field, similar to the Ag reference signal. The Knight shift of Peak 2 changes sign between 1 and 2~T, while that of Peak 1 remains nearly constant. In addition, the volume fraction associated with Peak 1 drops to zero above $H_\textrm{C}$. Figure~\ref{Figure_TF-1}(c) compares muon Knight shifts of Peaks 1 and 2 (the left y axis) with those from the scaled bulk magnetization (the right y axis), showing a good, reasonable agreement.

As shown in Fig.~\ref{Figure_TF-1}(d), for $T$~$\leq$~4~K, the volume fraction of Peak 1 ranges from 2.0\% to 2.94\% with an average of ~2.63\%. Also, as a function of field, its fraction increases from ~2.26\% at 1 T to ~5.7\% at 5.6~T. Although this level of the fraction is small, this feature is reproducible, robust against changes in the fitting window and initial parameters by improving the fit quality. We therefore regard Peak 1 as a genuine sample signal. The field dependence of the muon Knight shift for Peak1 agrees well with the scaled bulk magnetization at 2~K~[Fig.~\ref{Figure_TF-1}(c)]. These results collectively point to a field-induced quantum phase transition at $H_\textrm{C}$~=~5.7~T, consistent with previous reports identifying a transition from an antiferromagnetic to a quantum-disordered phase~\cite{Lin2024}. This transition has also been interpreted as a metamagnetic quantum critical endpoint, as studied via capacitance dilatometry~\cite{Arneth2024}. A similar field-induced transition has also been reported recently from electron spin resonance spectroscopy and magnetization measurements~\cite{Bischof2025}.

\begin{figure*}[t!]
	\centering
	\includegraphics[width=\linewidth]{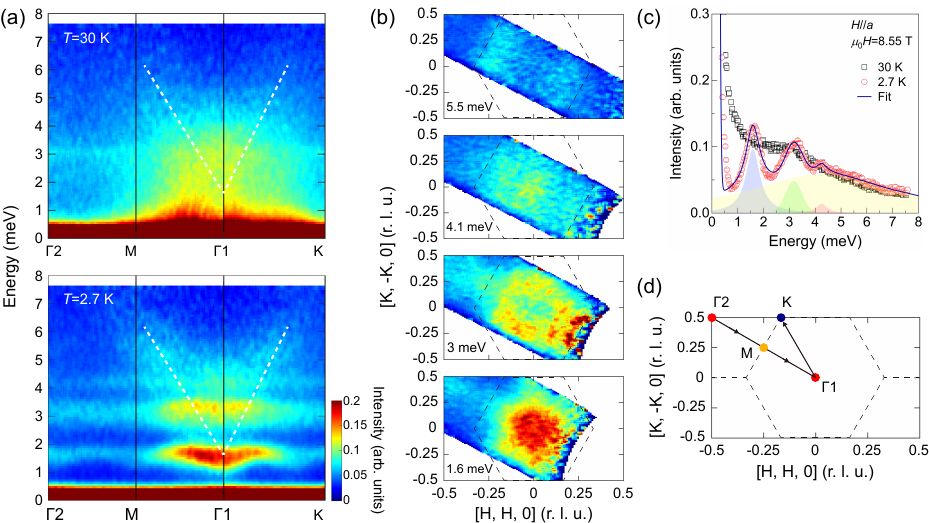}
	\caption{(a),(b) False-color plots of inelastic neutron-scattering intensity along the high-symmetry path $\Gamma2-\textrm{M}-\Gamma1-\textrm{K}$ at 30~and 2.7~K. White dashed lines highlight the V-shaped dispersions (guides to the eye). (b) Constant-energy cuts at 2.7~K in the (H, K, 0) plane integrated over L~=~[$-$2.5, 2.5] and energy ranges of [1, 2.2], [2.5, 3.5], [3.7, 4.5], and [5, 6]~meV. (c) Constant-momentum cuts at the $\Gamma$ point, integrated over H~=~[$-$0.25, 0.25] and K~=~[$-$0.5, 0.5] at 2.7~and 30~K. The solid line shows a fit using a sum of four pseudo-Voigt functions; shaded peaks indicate distinct magnetic excitations. (d) Schematic of the (H, K, 0) reciprocal space plane showing high-symmetric path $\Gamma2-\textrm{M}-\Gamma1-\textrm{K}$. The dashed hexagon marks the Brillouin zone boundary.}
	\label{Figure_INS}
\end{figure*}

To investigate the thermal evolution of spin correlations across different electronic phases, we conducted temperature-dependent TF-$\mu$SR measurements at 1~T and 8~T. As shown in Fig.~\ref{Figure_TF-2}(a), only a single sample signal (Peak 2) is observed at 1~T and 100~K, along with the Ag reference peak. The muon-spin relaxation rate $\lambda_\textrm{TF}$ of Peak 2 begins to increase below $T_\textrm{N1}$, confirming its association with the onset of antiferromagnetic order. This is consistent with ZF-$\mu$SR results, as illustrated in Figs.~\ref{Figure_ZF}(c)$-$~\ref{Figure_ZF}(f).

Upon cooling, Peak 1 appears below $T_\textrm{N2}=4$~K, with the relaxation rate remaining nearly constant below $T_\textrm{N2}$ [see Fig.~\ref{Figure_TF-2}(c)]. The absence of a drop in $\lambda_\textrm{TF}$ below $T_\textrm{N2}$ suggests that residual spin fluctuations persist even in the magnetically ordered phase. The muon Knight shift of Peak 2 increases as the temperature decreases below $T_\textrm{N1}$, changes sign at $T_\textrm{N2}$, and becomes nearly temperature-independent at lower temperatures [Fig.~\ref{Figure_TF-2}(d)]. These behaviors indicate the presence of multiple magnetic transitions upon cooling, consistent with previous reports~\cite{Lin2021, Lee2021:NMR}. Accordingly, the appearance of Peak 1 only below $T_\textrm{N2}$ in the TF-$\mu$SR data, as shown in Fig.~\ref{Figure_TF-2}(c) and~\ref{Figure_TF-2}(d), can be understood in terms of spin rearrangement or reorientation that reduces the transverse component or the width of the internal field distributions, thereby allowing a coherent narrow TF component to become observable. Additionally, the applied field can modify the population of triple-$q$ magnetic domains, enhancing the visibility of $T_\textrm{N2}$ in the TF-$\mu$SR results at 1~T, whereas ZF-$\mu$SR may not exhibit a distinct anomaly at this temperature as in earlier $\mu$SR studies~\cite{Jiao2024, Miao2024}. The slight difference between our $T_\textrm{N2}=4$~K and the 5 to 7 K anomalies reported previously~\cite{Yao2020, Lee2021:NMR, Zhang2024} could be attributable to probe-dependent sensitivity. It is unclear why Peak 1 was not found in the ZF-$\mu$SR data.

In contrast, under a magnetic field of 8~T, only a broad sample signal (Peak 2) is detected across the entire temperature range [Fig.~\ref{Figure_TF-2}(b)]. At 8~T, the linewidth of the Ag reference increases substantially upon cooling, suggesting an additional contribution near the Ag reference signal, possibly arising from field-induced disordered magnetism and enhanced quantum fluctuations. This observation is qualitatively consistent with our neutron results, demonstrating the coexistence of spin-wave modes and a spinon-like contribution (to be discussed in the next subsection) while retaining a residual static component within the $\mu$SR time window. Because this contribution overlaps with the Ag signal, adding an extra component precludes reliable quantitative analysis. Therefore, we adopted the simplest model and calculated the muon Knight shift by referencing the precession frequency of the Ag signal. The extracted parameters are presented in Figs.~\ref{Figure_TF-2}(e) and~\ref{Figure_TF-2}(f). Note that the instrument's magnetic field inhomogeneity is an order of 0.1~mT. It is too small to account for the observed Ag linewidth anomaly, which is not inconsistent with our interpretation.

The relaxation rate $\lambda_\textrm{TF}$ exhibits a plateau-like feature below $T_\textrm{N2}$ [Fig.~\ref{Figure_TF-2}(e)]. Since $\lambda_\textrm{TF}$ reflects the width of the local field distribution, this nearly constant behavior below $T_\textrm{N2}$ points to weak static moments and persistent quantum fluctuations in the field-induced quantum-disordered state. We further estimated the hyperfine coupling field of Peak 2 by correlating the muon Knight shift with the magnetic susceptibility~\cite{Clogston1961, Clogston1964}. The Knight shift ($K(T)$) is expressed as $K(T)=K_\textrm{spin}+K_\textrm{orb}$, where $K_\textrm{spin}$ and $K_\textrm{orb}$ are the spin and orbital contributions, respectively. The orbital term $K_\textrm{orb}$ is temperature-independent, while $K_\textrm{spin}$ is given by $K_\textrm{spin}=A_\textrm{hf}\chi/N\mu_\textrm{B}$, where $A_\textrm{hf}$ is the hyperfine coupling constant, $N$ is the Avogadro number, and $\chi(T)$ is the static magnetic susceptibility. As depicted by the solid orange lines in Figs.~\ref{Figure_TF-2}(d) and~\ref{Figure_TF-2}(f), $-K_\mu(T)$ is well correlated with $\chi(T)$ above $T_\textrm{N1}$ at $\mu_0H_\textrm{ext}=1$~T, and above 20~K at $\mu_0H_\textrm{ext}=8$~T. From the linear relationship observed in the Clogston--Jaccarino plot [Fig.~\ref{Figure_TF-3}]~\cite{Clogston1961, Clogston1964}, we estimated the hyperfine coupling constants to be $|A_\textrm{hf}|=95(6)~\textrm{mT}/\mu_\textrm{B}$ for 1~T and $|A_\textrm{hf}|=89(6)~\textrm{mT}/\mu_\textrm{B}$ for 8~T. These values are in good agreement with those obtained from previous nuclear magnetic resonance studies~\cite{Lee2021:NMR, Kikuchi2022}. Note that the extracted hyperfine coupling constants are comparable to those reported for other Co-based frustrated magnets 87.2 and 116.6~mT/$\mu_\textrm{B}$ for Na$_3$Co$_2$SbO$_6$~\cite{Hu2024} and 220-310~mT/$\mu_\textrm{B}$ for BaCo$_2$V$_2$O$_8$~\cite{Kuo2009}, respectively.

Earlier studies report three characteristic temperatures, $T_\textrm{N1}=26$~K, $T_\textrm{f}=6$~K, and $T_\textrm{N2}=4$~K~\cite{Lee2021:NMR,Jiao2024}, whereas our TF-$\mu$SR data collected at 1~T resolve only $T_\textrm{N1}$ and $T_\textrm{N2}$. A distinct anomaly at $T_\textrm{f}$ is not separately visible, possibly due to sparse measurement temperature points (10, 15, 25~K) near $T_\textrm{f}$. Nevertheless, the sudden jump in $\lambda_\textrm{TF}$ and $K$ between 15~and 20~K could relate to a subtle change in magnetic structure at $T_\textrm{f}$, interpreted as a modulation of the magnetic domains~\cite{Jiao2024}. The microscopic origin of two signals, Peaks 1 and 2, from the sample remains unclear. It might derive from two muon stopping sites, warranting \textit{ab initio} calculations in the future. One possible origin is two sites having inequivalent local fields arising from the triple $q$ magnetic structure in the limit of zero field~\cite{Yao2023}.

\subsection{Inelastic neutron scattering at 8.55~T}
\label{sec:INS}
To further investigate the spin dynamics within the field-induced quantum-disordered state, we performed INS measurements at $\mu_0H=8.55$~T with the magnetic field applied along the $a$ axis, perpendicular to the Co-Co bond direction. Figure~\ref{Figure_INS} summarizes the results of our INS measurements. Figure~\ref{Figure_INS}(a) shows the raw neutron scattering intensity as a function of energy transfer and the scattering wave vector at 30~and 2.7~K, along the high-symmetry direction in reciprocal space [see Fig.~\ref{Figure_INS}(d)]. Figure~\ref{Figure_INS}(b) displays magnetic excitations in the (H, K, 0) scattering plane at selected energy transfers, whereas Figure~\ref{Figure_INS}(c) presents a constant-energy cut at the $\Gamma$ point.

In the paramagnetic phase at 30~K [upper panel of Fig.~\ref{Figure_INS}(a)], we observe diffuse, thermally damped magnetic excitations centered at around the $\Gamma$ point in the 0$-$4~meV range. Weak V-shaped dispersions are superimposed on these diffusive excitations, extending up to 7~meV. As the temperature decreases, the magnetic excitations sharpen considerably.

In the low-energy regime at 2.7~K, the broad excitations observed at 30~K evolve into three distinct features: (i) a concave dispersive mode between 1 and 2.2~meV, (ii) a flat, oval-shaped band spanning between 2.5 and 3.5~meV, and (iii) a nearly flat band centered at around 4.1~meV near the $\Gamma$ point. At zero field, previous studies~\cite{Yao2022, Lin2024} reported strong magnon excitations at the $M$ point, consistent with zigzag antiferromagnetic order. In contrast, our data reveal that dominant magnetic excitations shift from the $M$ point to the $\Gamma$ point above the metamagnetic transition at $H_\textrm{C}$, consistent with prior observations~\cite{Lin2024}. The high-energy branch exhibits a V-shaped dispersions centered at $\Gamma$ that overlaps with low-energy dispersions, producing a mixed excitation spectrum. This V-shaped feature is complementary to the previously reported continuum dispersion and is consistent with calculated spectra using variational Monte Carlo methods on the Kitaev spin model under field~\cite{Lin2024}.

At ambient fields, a previous INS study reports dispersive and gapped magnetic excitations~\cite{Yao2022}, which are expected to be gapless at the field-induced phase transition near $H_\textrm{C}$ via a quantum phase transition. At higher magnetic fields, these excitations will become gapped again as they gain Zeeman energies. We interpret the three observed gapped, dispersive, low-energy modes in our data as stemming from partially polarized ferromagnetic spins in the intermediate magnetic state above $H_\textrm{C}$. This may indicate a precursor to the fully polarized magnetic phase at higher fields. Magnon softening is anticipated near the $\Gamma$ point, corresponding to the wave vector $q$ = (0, 0, 0). Although the V-shaped excitations suggest fractionalized excitations, their overlap with the magnon branch from the intermediate state complicates a model-independent separation of continuum and magnon contributions.

The magnetic continuum can also be examined in a constant-energy slice, as shown in Fig.~\ref{Figure_INS}(b). At $E=1.6$~meV, a strong and circular signal is observed at the $\Gamma$ point, which matches the concave dispersion found in Fig.~\ref{Figure_INS}(a). It is followed by the spectra forming a ring-like structure at $E=3$~meV, which corresponds to the flat, oval-shaped band in Fig.~\ref{Figure_INS}(a). At $E=4.1$~meV, a broad continuum of excitations spans the Brillouin zone, with maximum intensity still near the $\Gamma$ point. At $E=5.5$~meV, spectral weight shifts toward the $M$ point of the first Brillouin zone, consistent with the V-shaped characteristic found in Fig.~\ref{Figure_INS}(a). This distribution of spin dynamics in momentum-energy space cannot be accounted for by a conventional two-magnon continuum; instead, the high-energy continuum likely reflects fractionalized spin excitations.

Figure~\ref{Figure_INS}(c) shows the constant-momentum cut in the $\Gamma$ point to track the evolution of excitations upon cooling. At 30~K, a broad, gapless continuum is observed, consistent with diffuse spin excitations. In contrast, at 2.7~K, the spectrum reveals well-defined magnetic signals at lower energies. To analyze these features phenomenologically, we fitted the data using a sum of four pseudo-Voigt functions, one of which accounts for the elastic line. This analysis identified at least three distinct magnetic excitations centered at approximately 1.6, 3.0, and 4.9~meV [shaded peaks in Fig.~\ref{Figure_INS}(c)]. The magnetic excitation at 4.9~meV is particularly broad, with a full width at half maximum of 4.4~meV, extending into the lower-energy region. This behavior reflects the V-shaped dispersive mode observed in Fig.~\ref{Figure_INS}(a), and suggests the persistence of fractionalized excitations across temperatures within the field-induced quantum-disordered state. These findings correlate with the disordered spin dynamics detected in the muon measurements [Fig.~\ref{Figure_TF-2}(e)]. Our results thus demonstrate that the intermediate phase hosts dichotomous magnetic excitations: (i) higher-energy, V-shaped dispersions arising from fractionalized, unquenched spins and (ii) lower-energy, weakly dispersive flat bands associated with partially polarized ferromagnetic spins. Together, these two distinct excitation types provide compelling evidence for a spin-liquid--like state coexisting with partial spin polarization.

\section{Conclusion}
\label{sec:conclusion}
In summary, we investigated the ambient crystal structure and the spin dynamics of the field-induced intermediate phase in the 3$d$ honeycomb magnet \NCTO, a promising platform for exploring the Kitaev physics with distinct electronic energy. Neutron diffraction refinements at 290~K identified a triangular ordering of Na ions between Co-based honeycomb layers, resolving longstanding ambiguities in structural models. TF-$\mu$SR measurements revealed a metamagnetic transition at 5.7~T, as well as weak static magnetism at 8~T, indicative of an intermediate quantum-disordered state. INS at 8.55~T uncovered a dual excitation spectrum composed of high-energy, dispersive spinon-like excitations and low-energy, weakly dispersive modes attributed to partially polarized ferromagnetic moments. These results demonstrate that the intermediate field-induced state is characterized by a spin liquid--like phase embedded within a partially polarized magnetic background, preserving strong quantum fluctuations. Our findings position \NCTO as a model system for investigating field-tuned quantum phenomena in 3$d$ Kitaev magnets.

\section*{Acknowledgments}
This work was supported by the Institute for Basic Science (IBS-R011-Y3 and IBS-R034-Y1) and Advanced Facility Center for Quantum Technology at Sungkyunkwan University. Part of this study was performed using facilities at IBS Center for Correlated Electron Systems, Seoul National University. The work at SKKU was supported by the National Research Foundation (NRF) of Korea (Grants No. RS-2023-00209121 and No. 2020R1A5A1016518). S.L. acknowledges support from the Institute for Basic Science (IBS-R014-Y2). The work at Rutgers University was supported by the DOE under Grant No. DOE: DE-FG02-07ER46382. This work is partially based on experiments performed at the Swiss Muon Source S$\mu$S (Paul Scherrer Institute, Villigen, Switzerland) under Proposals No. 20212979, No. 20221299, and No. 20222837. $\mu$SR measurements were conducted at the HAL-9500 spectrometer of the Swiss Muon Source (Paul Scherrer Institute, Villigen, Switzerland) under proposals 20221299 and 20222837~\cite{muSR:data}. The neutron diffraction (SXD, proposal No. RB2190054~\cite{Choi2021}) and inelastic neutron scattering data (LET, proposal No. RB2210324~\cite{Choi2022}) presented in this work are available in the ISIS database.

\section*{Data Availability}
The data that support the ﬁndings of this article are openly
available~\cite{muSR:data, Choi2021, Choi2022}.

\section*{Appendix}
\subsection*{Appendix A: Phase diagram}

\begin{figure}[h]
	\centering
	\includegraphics[width=1\linewidth]{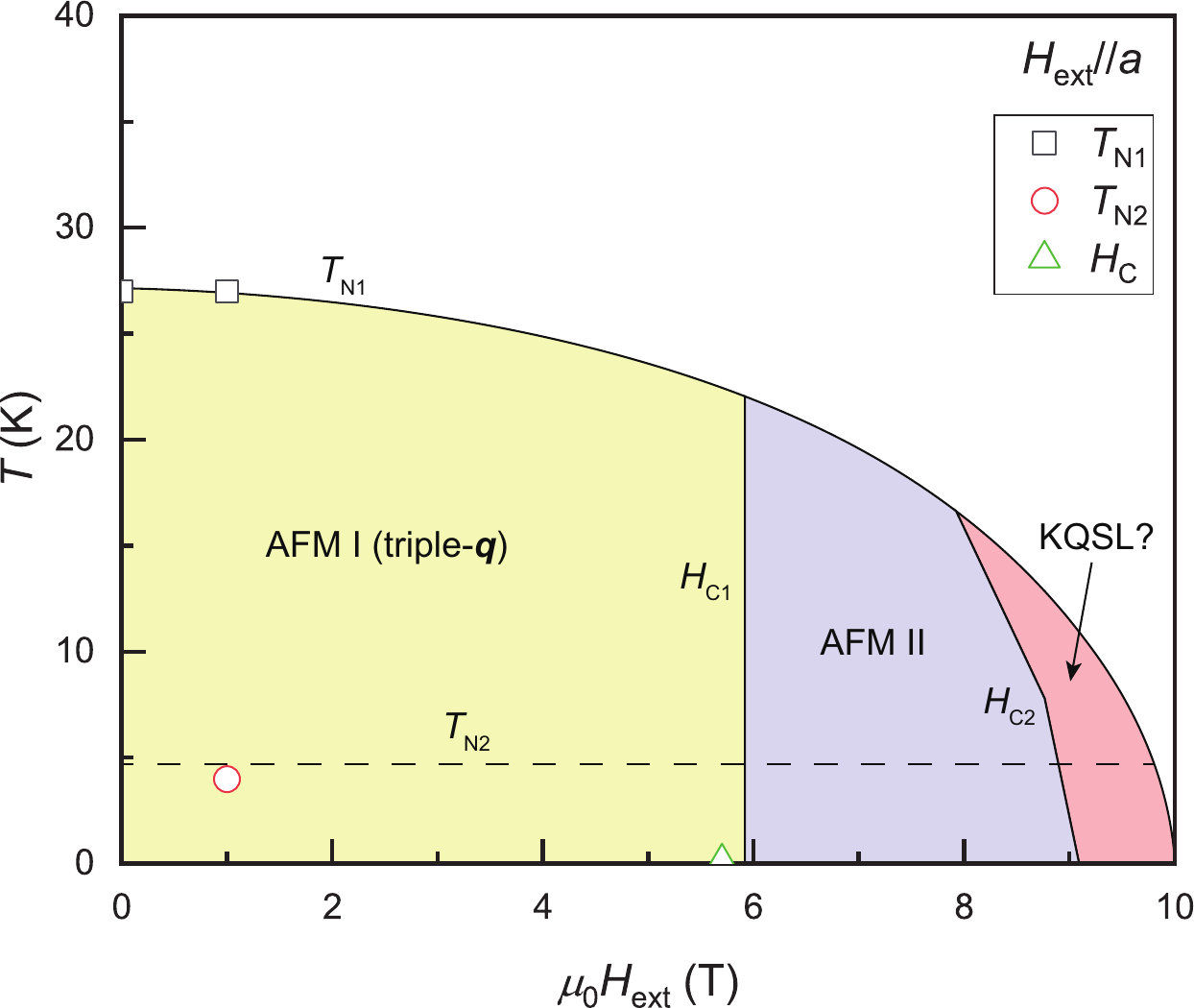}
	\caption{Schematic $T$-$H$ phase diagram of Na$_2$Co$_2$TeO$_6$ for $H$~//~$a$. The horizontal dashed line indicates the lower magnetic transition temperature $T_\textrm{N2}$, and the vertical solid lines denote the lower $H_\textrm{C1}$ and upper $H_\textrm{C2}$ transition fields. The shaded area highlights the distinct phases. KQSL denotes a Kitaev quantum spin-liquid state.}
	\label{Figure_PD}
\end{figure}

Figure~\ref{Figure_PD} displays the schematic $T$-$H$ phase diagram of \NCTO. The low-field ordered state AFM I is interpreted as a triple-$q$ antiferromagnetic order that can be considered as the superposition of three zigzag configurations rotated by 120~$^\circ$~\cite{Yao2023, Jin2025}. In contrast, the AFM II is characterized by a lattice contraction for $H$~//~$a$, indicating another AFM phase distinct from the AFM I state~\cite{Zhang2024}. The transition temperatures $T_\textrm{N1}$ and $T_\textrm{N2}$, along with the critical field $H_\textrm{C}$ extracted from ZF- and TF-$\mu$SR results, align well with the reported phase boundaries~\cite{Zhang2024, Lin2021}. Additionally, our INS data at 8.55~T reveal a well-defined low-$E$ magnon branch and a V-shaped dispersion near the $\Gamma$ point, suggesting that the AFM II state is retained while exhibiting proximate Kitaev spin-liquid characteristics.

\bibliography{ref}

\end{document}